\documentclass[aps,prl,twocolumn,superscriptaddress,nofootinbib,floatfix]{revtex4-2}

\newif\ifdraftmarks \draftmarkstrue

\usepackage{amsmath,amssymb}
\usepackage{bm}
\usepackage{graphicx}
\usepackage{xcolor}
\usepackage[colorlinks=true,allcolors=blue]{hyperref}

\begin{document}

\title{Rule of thumb for tensor perturbations from generic sources during inflation}

\author{Kai~Schmitz}
\affiliation{Institute for Theoretical Physics, University of M\"{u}nster, 48149 M\"{u}nster, Germany}
\affiliation{Kavli IPMU (WPI), UTIAS, The University of Tokyo, Kashiwa, Chiba 277-8583, Japan}
\author{Oleksandr~Sobol}
\affiliation{Institute for Theoretical Physics, University of M\"{u}nster, 48149 M\"{u}nster, Germany}
\affiliation{Physics Faculty, Taras Shevchenko National University of Kyiv, 01601 Kyiv, Ukraine}
\author{Levin~Wissing}
\affiliation{Institute for Theoretical Physics, University of M\"{u}nster, 48149 M\"{u}nster, Germany}

\date{\today}

\begin{abstract}
We consider gravitational waves (GWs) induced during cosmic inflation by a generic source of anisotropic stress. Usually, the GW spectrum requires an involved, model-specific computation. We show that it is captured by a simple rule of thumb, $\mathcal{P}_h(k)\simeq96\,\langle\beta\alpha\rangle_k^2$, where the brackets denote a time integral of the energy fraction $\alpha$ of the source times the anisotropy $\beta$ of its stress, weighted according to its characteristic momentum. With parameters estimated from elementary considerations, the rule reproduces the spectra from axion inflation, a spectator axion, a first-order phase transition, and bursts of scalar particles during inflation with remarkable accuracy. As a supplement of advanced, possibly machine-driven methods, our rule and the simple physical picture behind it thus stand out as a means to strengthen the human understanding of complex GW signals. 
\end{abstract}

\maketitle


\emph{Introduction.}---Vacuum fluctuations of the transverse and traceless part of the metric produced during inflation lead to a stochastic background of gravitational waves (GWs) with the nearly scale-invariant power spectrum $\mathcal{P}_h^{\rm vac}=2H^2/(\pi^2M_{\mathrm{P}}^2)$~\cite{Grishchuk:1974ny,Starobinsky:1979ty,Rubakov:1982df,Fabbri:1983us,Abbott:1984fp}, which is determined by the Hubble parameter $H$ alone. Given the bound on the tensor-to-scalar ratio from the cosmic microwave background (CMB)~\cite{BICEP:2021xfz}, this signal is far below the sensitivity of pulsar-timing arrays and laser interferometers~\cite{Guzzetti:2016mkm,Caprini:2018mtu}. The situation changes drastically if additional fields are excited during inflation. Their anisotropic stress sources tensor perturbations in addition to the vacuum ones, with a spectrum that can be strongly scale-dependent, chiral, and large enough to be observed at CMB, pulsar-timing, or interferometer scales~\cite{Guzzetti:2016mkm,Caprini:2018mtu,Bartolo:2016ami,LISACosmologyWorkingGroup:2024hsc,NANOGrav:2023hvm,EPTA:2023xxk}. Well-studied examples are gauge fields amplified by an axionlike inflaton~\cite{Anber:2006xt,Anber:2009ua,Durrer:2010mq,Sorbo:2011rz,Barnaby:2010vf,Barnaby:2011vw,Cook:2011hg,Barnaby:2011qe,Domcke:2016bkh} or spectator fields~\cite{Barnaby:2012xt,Namba:2015gja,Peloso:2016gqs,Caravano:2024xsb,Dimastrogiovanni:2016fuu}, scalar quanta produced when their mass passes through zero~\cite{Chung:1999ve,Cook:2011hg,Senatore:2011sp}, excited states of light scalar fields~\cite{Fumagalli:2021mpc}, and colliding bubbles in a first-order phase transition~\cite{Jiang:2015qor,Wang:2018caj,An:2020fff,An:2022cce}.

However, in each of these models, the tensor spectrum follows from a dedicated and often laborious calculation. Indeed, one needs the mode functions of the source fields, the unequal-time correlator of their stress, a convolution over momenta, and two time integrals with the Green function. Therefore, the results are typically condensed into model-specific fitting formulas, whose range of validity is easily exceeded, e.g., when the source backreacts on the background. Nowadays, the full calculation can be carried out numerically even in strongly backreacting regimes (see, e.g., Refs.~\cite{Iarygina:2023mtj,Sharma:2024nfu,vonEckardstein:2025oic,vonEckardstein:2025elq,Zhang:2025cyd,Zou:2026wzi}), although it remains long and costly. Moreover, it acts as a black box: it yields the spectrum but shows neither which properties of the source determine its amplitude, shape, and position nor how the result would change for another source.

In this \textit{Letter}, we show that much less information is sufficient for a reliable estimate. For short-lived sources in the radiation-dominated era, a rule of thumb based on the energy fraction, equation of state, and stress anisotropy of the source was proposed in Ref.~\cite{Giblin:2014gra}. Here, we derive its counterpart for inflation, where a source can act for many $e$-folds and at any scale relative to the horizon, and where the modes freeze after horizon crossing. Our starting point is that tensor modes respond to any source through the same Green function and that a given mode is sourced efficiently only during a few $e$-folds. Then, only four time-dependent characteristics of the source matter: the fraction $\alpha$ of the total energy density that it carries, the degree of anisotropy $\beta$ of its stress, its characteristic momentum $\kappa$ in units of the Hubble scale, and its chirality $\chi$. The resulting rule of thumb, Eq.~\eqref{eq:sum}, expresses the induced tensor power spectrum in terms of a single weighted time integral of the product $\beta\alpha$. Since $\alpha$, $\beta$, $\kappa$, and $\chi$ have a transparent physical meaning, the rule also allows one to understand the results of exact computations. Thus, it does not replace such computations but complements them, providing a unified physical language for different classes of sources. 

As a testbed, we consider three sources of very different nature: a source that grows continuously at the horizon scale and backreacts on the background (axion inflation and axion spectator models), a short burst deep inside the horizon (a phase transition), and a gas of particles that quickly become nonrelativistic (scalar bursts). In each case, the rule with parameters fixed by elementary reasoning is compared with the full computation in the literature, which is exact under the assumptions made there. The detailed derivation and the conditions of validity are given in the companion paper~\cite{companion}. Throughout the \textit{Letter}, we use natural units, $\hbar=c=1$; $M_{\mathrm{P}}$ is the reduced Planck mass, and primes (overdots) denote derivatives with respect to conformal (cosmic) time.


\emph{Rule of thumb.}---Tensor perturbations $h_{ij}$ of the spatially flat metric $ds^2=a^2(\tau)[d\tau^2-(\delta_{ij}-h_{ij})dx^idx^j]$ obey the equation
\begin{equation}\label{eq:eom}
h_{ij}''+2\mathcal{H}h_{ij}'-\nabla^2h_{ij}=-\frac{2}{M_{\mathrm{P}}^2}\,a^2\sigma_{ij},
\end{equation}
where $\mathcal{H}=a'/a$ and $\sigma_{ij}$ is the transverse-traceless (TT) part of the stress tensor of the source. Expanding $h_{ij}$ and $\sigma_{ij}$ in circular polarizations, $\lambda=\pm$, we define their power spectra per logarithmic interval of comoving momentum $k$ by $\langle\sigma_{ij}\sigma_{ij}\rangle=\sum_\lambda\int d\ln k\,\mathcal{P}_\sigma^\lambda(k)$, and likewise for $h_{ij}$.

Solving Eq.~\eqref{eq:eom} with the retarded Green function of tensor modes in de Sitter space, $G_k(\tau_e,\tau)$, we obtain at the moment $N_e$ at which the spectrum is evaluated
\begin{equation}\label{eq:h}
h_\lambda(\bm{k})=-\frac{2}{M_{\mathrm{P}}^2H^2}\int^{N_e}\! dN\,W(x,x_e)\,\sigma_\lambda(N,\bm{k}),
\end{equation}
with number of $e$-folds $N=\ln a$, the shorthand $x_e\equiv k/(a_eH)=x\,e^{N-N_e}$, and the kernel $W\equiv aH\,G_k(\tau_e,\tau)$, which is the Green function written in these variables,
\begin{equation}\label{eq:W}
W(x,x_e)=\frac{(1+xx_e)\sin(x-x_e)-(x-x_e)\cos(x-x_e)}{x^3}.
\end{equation}
Physically, the kernel quantifies how efficiently a source acting at the moment $N$ excites the mode with wavenumber $k$. If the mode is far outside the horizon at $N_e$ and the source is not concentrated in the last $e$-fold before $N_e$, one can set $x_e\to0$. Then the kernel reduces to $W(x)\equiv W(x,0)=(\sin x-x\cos x)/x^3$: $W\simeq1/3$ after horizon crossing ($x\ll1$), whereas for $x\gg1$, it oscillates and decays as $x^{-2}$. We use this limit below unless stated otherwise. According to Eq.~\eqref{eq:h}, the induced spectrum $\mathcal{P}_h^\lambda$ is a double time integral over the unequal-time correlator of $\sigma_\lambda$, which makes exact computations laborious. In order to avoid it, we make three approximations.

(i) \emph{Coherence.} We replace the unequal-time correlator with $[\mathcal{P}_\sigma^\lambda(N_1,k)\,\mathcal{P}_\sigma^\lambda(N_2,k)]^{1/2}$, as if each Fourier mode of the source evolved deterministically (the so-called totally coherent source~\cite{Caprini:2009fx}). By the Cauchy--Schwarz inequality, this is the largest value the correlator can take. The double integral then becomes a square:
\begin{equation}\label{eq:coh}
\mathcal{P}_h^\lambda(k)\simeq\bigg[\frac{2}{M_{\mathrm{P}}^2H^2}\int\! dN\,W(x)\sqrt{\mathcal{P}_\sigma^\lambda(N,k)}\,\bigg]^2 .
\end{equation}

(ii) \emph{Universal shape.} A source built from fields with a finite correlation length $1/k_*$ is white noise on larger scales, $\mathcal{P}_\sigma\propto k^3$~\cite{Caprini:2009fx}, and has little power at $k\gg k_*$. We interpolate with the ansatz $\mathcal{P}_\sigma^\lambda\propto p_\lambda\,y^3e^{-3y}$, $y\equiv k/k_*$, which peaks at the characteristic momentum $k_*\equiv\kappa\,aH$. The weights $p_+=\chi/(1+\chi)$ and $p_-=1/(1+\chi)$ distribute the power between the two helicities according to the chirality $\chi\equiv\mathcal{P}_\sigma^+/\mathcal{P}_\sigma^-$ of the source.

(iii) \emph{Amplitude.} If the dominant energy condition holds, the principal stresses of a source are limited by its local energy density, $|p_i|\le\rho$, so that the traceless part $\pi_{ij}$ of the stress satisfies $\pi_{ij}\pi_{ij}\le\frac83\rho^2$, and the TT projection can only reduce it. Thus, we write
\begin{equation}\label{eq:beta}
\langle\sigma_{ij}\sigma_{ij}\rangle=\tfrac83\,\beta^2\rho_s^2 ,
\end{equation}
where $\rho_s\equiv\langle\rho\rangle$ and $\beta$ is the anisotropy parameter. It vanishes for a perfect fluid and does not exceed unity if $\rho$ is homogeneous; in general, $\beta$ can be slightly larger than unity because $\langle\rho^2\rangle\ge\langle\rho\rangle^2$.

With the energy fraction $\alpha\equiv\rho_s/(3M_{\mathrm{P}}^2H^2)$, approximations (i)--(iii) lead to the rule of thumb
\begin{align}
\mathcal{P}_h^\lambda(k)&\simeq96\,\big\langle\beta\alpha\sqrt{p_\lambda}\,\big\rangle_k^2,\label{eq:rule}\\
\langle X\rangle_k&\equiv\int\! dN\,W(x)\,F\Big(\frac{x}{\kappa}\Big)X(N),\label{eq:avg}
\end{align}
where $F(y)=\sqrt{27/2}\,y^{3/2}e^{-3y/2}$ is the square root of the shape function, normalized as $\int d\ln y\,F^2=1$, and $x$, $\kappa$, and $X$ are taken at the moment $N$. In this \textit{Letter}, we restrict ourselves to the induced spectrum summed over the helicities,
\begin{equation}
\label{eq:sum}
\mathcal{P}_h^\mathrm{ind}(k)\equiv \sum_{\lambda}\mathcal{P}_h^\lambda(k)\simeq96\,\langle\beta\alpha\rangle_k^2,
\end{equation}
which does not depend on $\chi$ as long as the latter varies slowly. Since the sourced modes are uncorrelated with the vacuum ones, spectrum~\eqref{eq:sum} simply adds to $\mathcal{P}_h^{\rm vac}$.

For a long-lived source, the weight $W\,F$ singles out the $\approx2$ $e$-folds during which the peak of the source spectrum, $k_*(N)$, sweeps through $k$. For constant parameters, $\langle\beta\alpha\rangle_k=\beta\alpha\,\langle1\rangle_k$, and the remaining integral can be computed exactly:
\begin{equation}\label{eq:const}
\langle1\rangle_k=\frac{\sqrt{\pi}}{3}\,\bigg[\frac{2}{1+\sqrt{1+4\kappa^2/9}}\bigg]^{3/2} .
\end{equation}
For $\kappa\ll1$, the spectrum in Eq.~\eqref{eq:sum} equals $(32\pi/3)\,(\beta\alpha)^2$ and exceeds the vacuum one for $\beta\alpha\gtrsim0.08\,H/M_{\mathrm{P}}$. In contrast, for a source peaked deep inside the horizon, $\kappa\gg1$, it is suppressed to $288\pi\,(\beta\alpha)^2/\kappa^3$: a mode meets the peak of the source spectrum, $x=\kappa$, deep inside the horizon, where $W$ oscillates and the sourcing averages out; it is sourced only around its horizon crossing, where $x/\kappa\ll1$, i.e., by the white-noise tail of the stress spectrum. Now, let us apply Eqs.~\eqref{eq:avg} and \eqref{eq:sum} to four models.


\begin{figure*}[t]
\includegraphics[width=\textwidth]{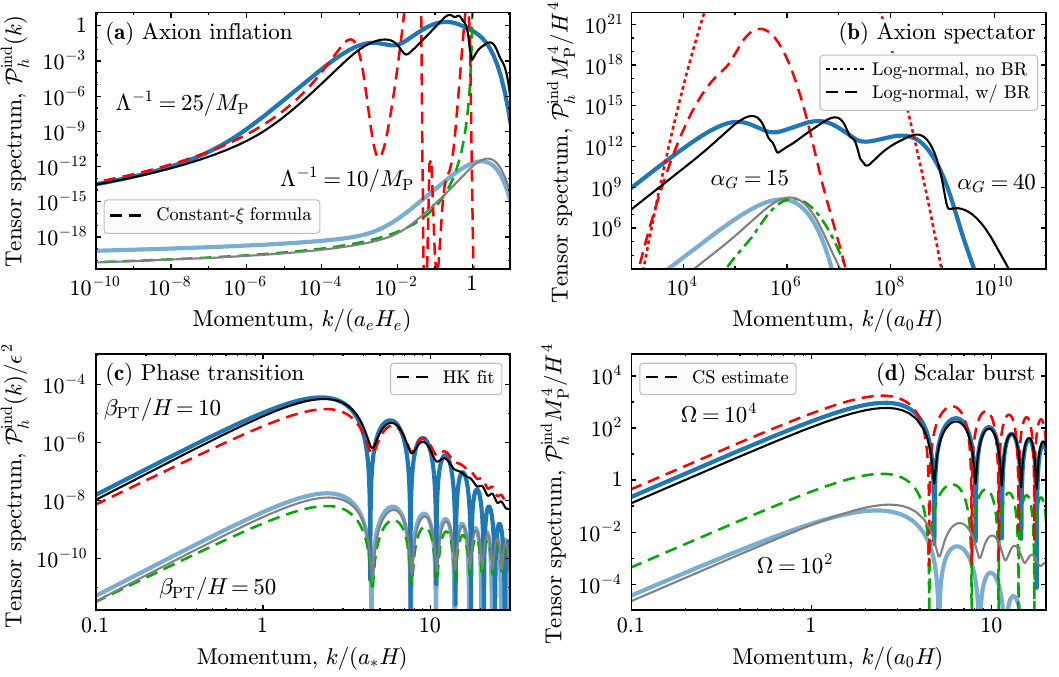}
\caption{Induced tensor power spectra, summed over the two helicities, from (a)~axion inflation, evaluated at the end of inflation (subscript~$e$); (b)~a spectator axion, where $a_0$ refers to the start of its evolution (slow-roll initial conditions at $\sigma_0=10^{-2}f$); (c)~a first-order phase transition; and (d)~a burst of scalar quanta, for the parameters given in the text. Black and gray lines: full computation; blue lines: rule of thumb, Eq.~\eqref{eq:sum}; darker (lighter) tones: upper (lower) set of curves. Red (green) lines show approximations from the literature for the upper (lower) set: (a)~the constant-$\xi$ result~\cite{Sorbo:2011rz,Barnaby:2011vw} computed with exact mode functions; (b)~the log-normal fit of Ref.~\cite{Namba:2015gja} without and with backreaction (BR), which coincide for $\alpha_G=15$ (dash-dotted line); (c)~the envelope result with the fit of Huber and Konstandin (HK)~\cite{Huber:2008hg}; and (d)~the estimate of Cook and Sorbo (CS)~\cite{Cook:2011hg}. Panel~(c) shows $\mathcal{P}_h^\mathrm{ind}$ divided by $\epsilon^2$, panels~(b) and (d) show it in units of $(H/M_{\mathrm{P}})^4$. The vacuum contribution is not included.}
\label{fig:spectra}
\end{figure*}

\emph{Axion inflation.}---Our first source is a U(1) gauge field amplified by a rolling axionlike inflaton $\phi$, $\mathcal{L}\supset-\frac14F_{\mu\nu}F^{\mu\nu}-\frac{\phi}{4\Lambda}F_{\mu\nu}\tilde F^{\mu\nu}$~\cite{Anber:2006xt,Anber:2009ua,Durrer:2010mq,Sorbo:2011rz,Barnaby:2010vf,Barnaby:2011vw}. The rolling renders one helicity of the gauge field tachyonically unstable, with a strength controlled by $\xi\equiv\dot\phi/(2\Lambda H)$, and the amplified field sources chiral GWs. We choose the parameters of the rule as follows. \emph{Energy-density fraction:} By definition, $\alpha=\langle\bm{E}^2+\bm{B}^2\rangle/(6M_{\mathrm{P}}^2H^2)$. \emph{Scale:} We identify $k_*$ with the energy-weighted root-mean-square momentum of the gauge field,
\begin{equation}\label{eq:kappaAx}
\kappa^2=\frac{\langle\bm{E}\cdot(\nabla\times)^2\bm{E}+\bm{B}\cdot(\nabla\times)^2\bm{B}\rangle}{a^2H^2\,\langle\bm{E}^2+\bm{B}^2\rangle}.
\end{equation}
Both $\alpha$ and $\kappa$ are expressed in terms of bilinear expectation values of the type evolved in the gradient expansion formalism (GEF)~\cite{Sobol:2019xls,Gorbar:2021rlt}, i.e., they follow directly from the background evolution. \emph{Anisotropy:} The energy of the gauge field is carried entirely by the vectors $\bm{E}$ and $\bm{B}$, which single out a direction at every point; we therefore take its stress to be maximally anisotropic, $\beta=1$. As a check, for constant $\xi\gg 1$ in de Sitter space, $\langle\bm{E}^2\rangle\approx 2.8\times10^{-4}\,H^4 e^{2\pi\xi}/\xi^3$ dominates over $\langle\bm{B}^2\rangle$ and $\kappa=3\sqrt{35}/(8\xi)\ll1$, so that Eqs.~\eqref{eq:sum} and \eqref{eq:const} give $(32\pi/3)\,\alpha^2\approx 7.2\times10^{-8}\,(H/M_{\mathrm{P}})^4e^{4\pi\xi}/\xi^6$. This reproduces the parametric dependence of the full result in the constant-$\xi$, constant-$H$ approximation~\cite{Sorbo:2011rz,Barnaby:2011vw}, and its numerical coefficient, $8.7\times10^{-8}$, to within $17\%$.

In realistic models, however, $\xi$ grows during inflation, and the gauge field eventually backreacts on the inflaton, which leads to a strongly nonlinear, oscillatory evolution~\cite{Garcia-Bellido:2023ser,vonEckardstein:2023gwk,Caravano:2022epk,Figueroa:2023oxc}. Figure~\ref{fig:spectra}(a) shows the spectra for $V=\frac12m^2\phi^2$ with $m=6\times10^{-6}M_{\mathrm{P}}$ and two couplings, $\Lambda^{-1}=10/M_{\mathrm{P}}$ and $25/M_{\mathrm{P}}$. The reference spectra are computed mode by mode on the backgrounds obtained with the GEF, including backreaction~\cite{vonEckardstein:2025oic,vonEckardstein:2025jug}, and the rule uses $\alpha$ and $\kappa$ of the same backgrounds. Since the source is strongest during the last $e$-folds, we replace $W(x)$ in Eq.~\eqref{eq:avg} with the full kernel $W(x,x_e)$, Eq.~\eqref{eq:W}. The dashed lines show the standard constant-$\xi$ result~\cite{Sorbo:2011rz,Barnaby:2011vw} with $H$ and $\xi$ taken at horizon crossing; we evaluate it with the exact mode functions of the gauge field instead of their large-$\xi$ approximation used there. It follows the GEF result only as long as $\xi$ changes slowly and fails during the last $e$-folds, where $\xi$ grows quickly and, for $\Lambda^{-1}=25/M_{\mathrm{P}}$, oscillates because of backreaction. In contrast, for both couplings, the rule follows the GEF result around the maximum of the spectrum near the end of inflation, which is the phenomenologically relevant part, and captures the main features caused by backreaction.

\emph{Spectator axion.}---Gauge fields can also be amplified by an axion $\sigma$ that is only a spectator during inflation~\cite{Barnaby:2012xt,Namba:2015gja,Peloso:2016gqs,Caravano:2024xsb}. We consider the potential $\frac12\mu^4[1+\cos(\sigma/f)]$ and the coupling $-\frac{\alpha_G\sigma}{4f}F_{\mu\nu}\tilde F^{\mu\nu}$, so that now $\xi=\alpha_G\dot\sigma/(2fH)$. The axion starts near the top of its potential, and $\xi$ peaks when it passes the inflection point. In slow roll and without backreaction, $\xi=\xi_*/\cosh[\delta H(t-t_*)]$ with $\delta\equiv\mu^4/(6H^2f^2)$, so that the GW spectrum has a localized peak~\cite{Namba:2015gja}. Since the source is again the gauge field, we choose $\alpha$, $\beta$, and $\kappa$ as for axion inflation and compute the reference spectra in the same way as before. As the source switches off long before the end of inflation, we use the kernel $W(x)$. Figure~\ref{fig:spectra}(b) shows the cases $\alpha_G=15$ and $40$ for $\delta=0.5$ and $f=10^4H$; since $H$ is constant, all spectra are proportional to $(H/M_{\mathrm{P}})^4$.

The dotted and dashed lines show the log-normal fit of Ref.~\cite{Namba:2015gja}, derived for this trajectory, with $\xi_*$ taken as the maximum of $\xi$ in the absence of backreaction (dotted) and as the first maximum of $\xi$ in the backreacting solution (dashed). For $\alpha_G=15$, backreaction is negligible, the two coincide (dash-dotted line), and all curves agree around the peak. For $\alpha_G=40$, the gauge field backreacts on the axion~\cite{Caravano:2024xsb}, which limits the growth of $\xi$ and spreads the signal over many $e$-folds. The fit then overestimates the signal by orders of magnitude, even with $\xi_*$ taken from the backreacting solution, whereas the rule, which needs only the energy density and the momentum scale of the actual background, follows the GEF result over the whole broad maximum.

\emph{First-order phase transition.}---Next, we consider a spectator sector that undergoes a first-order phase transition during inflation~\cite{Jiang:2015qor,Wang:2018caj,An:2020fff,An:2022cce}. Bubbles of the true vacuum nucleate at the rate $\Gamma\propto e^{\beta_{\mathrm{PT}}t}$, expand at the speed of light, and collide. For $\beta_{\mathrm{PT}}\gg H$, the transition completes within a fraction of an $e$-fold around $t=t_*$ ($N=N_*$, $a=a_*$), deep inside the horizon. The released vacuum energy, $\rho_{\mathrm{vac}}\equiv3\epsilon M_{\mathrm{P}}^2H^2$, is carried by the bubble walls, which source GWs once collisions break the spherical symmetry. In the envelope approximation~\cite{Kosowsky:1991ua,Kosowsky:1992vn,Huber:2008hg,Jinno:2016vai}, only the uncollided parts of thin walls are taken into account. Transferring its flat-space result to inflation as in Ref.~\cite{An:2020fff}, one obtains, in our notation,
\begin{equation}\label{eq:env}
\mathcal{P}_h^\mathrm{ind}(k)\Big|_{\rm env}=24\,\epsilon^2\Big(\frac{H}{\beta_{\mathrm{PT}}}\Big)^2\mathcal{S}(x_*)\,\Delta\Big(\frac{k}{a_*\beta_{\mathrm{PT}}}\Big),
\end{equation}
where $x_*=k/(a_*H)$, $\Delta$ is the flat-space spectrum, and $\mathcal{S}$ accounts for the evolution of the GWs during inflation: it is, essentially, $W^2$ averaged over the duration $1/\beta_{\mathrm{PT}}$ of the source and reduces to $W^2(x_*)$ for an instantaneous source. In Fig.~\ref{fig:spectra}(c), the black and gray lines use $\Delta$ evaluated numerically from the analytic expressions of Ref.~\cite{Jinno:2016vai}, and the dashed lines use the fit of Huber and Konstandin (HK) to their simulations~\cite{Huber:2008hg}, as adopted in Ref.~\cite{An:2020fff}.

The parameters of the rule follow from the same picture. \emph{Energy-density fraction:} A point remains in the false vacuum with probability $e^{-I}$, where $I\equiv e^{\beta_{\mathrm{PT}}(t-t_*)}$; this is also the probability that an element of a wall is uncollided. Summing the wall energies $\frac{4\pi}{3}R^3\rho_{\mathrm{vac}}$ of all bubbles with this weight, we obtain the energy density of the uncollided walls, $\rho_{\mathrm{vac}}Ie^{-I}$, i.e.,
\begin{equation}\label{eq:alphaPT}
\alpha(N)=\epsilon\,I\,e^{-I},\qquad I=\exp\Big[\frac{\beta_{\mathrm{PT}}}{H}(N-N_*)\Big],
\end{equation}
a burst with $\int\!\alpha\,dN=\epsilon H/\beta_{\mathrm{PT}}$. \emph{Anisotropy:} A wall moving at the speed of light has the stress of a null fluid, $T_{ij}=\rho_w\hat n_i\hat n_j$, where $\hat{\bm{n}}$ is its normal. Its traceless part satisfies $\pi_{ij}\pi_{ij}=\frac23\rho_w^2$, of which a TT projector with random orientation keeps the fraction $2/5$. Definition~\eqref{eq:beta} then gives $\frac83\beta^2=\frac25\cdot\frac23$, i.e., $\beta=1/\sqrt{10}$. \emph{Scale:} The natural scale is the bubble size. The uncollided walls have area $\beta_{\mathrm{PT}}Ie^{-I}$ per unit volume and thus mean surface energy $\sigma_w=\rho_{\mathrm{vac}}/\beta_{\mathrm{PT}}$, that of a bubble of radius $R_*=3\sigma_w/\rho_{\mathrm{vac}}=3/\beta_{\mathrm{PT}}$. Setting $k_*/a=2\pi/R_*$, we obtain
\begin{equation}\label{eq:kappaPT}
\kappa(N)=\frac{2\pi}{3}\,\frac{\beta_{\mathrm{PT}}}{H}\,e^{-(N-N_*)} .
\end{equation}

Figure~\ref{fig:spectra}(c) shows the cases $\beta_{\mathrm{PT}}/H=10$ and $50$. Since all curves scale as $\epsilon^2$, we plot $\mathcal{P}_h^\mathrm{ind}/\epsilon^2$. Around the main peak the rule agrees well with the envelope result, whereas the HK fit lies lower there. At larger $k$, the minima of the envelope result for $\beta_{\mathrm{PT}}/H=10$ are filled because $\mathcal{S}$ averages $W^2$ over the duration of the source, i.e., adds up the powers of the GWs emitted at different moments (incoherent sum), whereas the rule adds up their amplitudes (coherent sum), by approximation~(i).

\emph{Bursts of scalar particles.}---Finally, we consider a scalar field $\psi$ whose mass depends on the inflaton, $\mathcal{L}\supset-\frac12g^2(\phi-\phi_0)^2\psi^2$~\cite{Chung:1999ve,Cook:2011hg}. When $\phi$ crosses $\phi_0$ (at $t=t_0$, $N=N_0$, $a=a_0$), quanta of $\psi$ are produced nonadiabatically with the occupation numbers $n_p=\exp[-\pi p^2/(a_0^2g|\dot\phi_0|)]$~\cite{Kofman:1997yn,Cook:2011hg}. After that, their mass grows as $g|\dot\phi_0|(t-t_0)$, and the gas quickly becomes nonrelativistic and is diluted. The only parameter is $\Omega\equiv g|\dot\phi_0|/H^2\gg1$. As a reference, we compute numerically the tensor spectrum sourced by the two-point function of the stress of $\psi$, Eq.~(7) of Cook and Sorbo (CS)~\cite{Cook:2011hg}, with the exact mode functions of $\psi$ in de Sitter space and with the vacuum contribution subtracted as in CS, i.e., without the approximations that lead to the closed-form results in their work. The dashed lines in Fig.~\ref{fig:spectra}(d) show the estimate given in Eq.~(26) of CS, with its order-one coefficient set to unity (CS estimate).

For the rule, we need only bulk properties of the gas. In terms of $y\equiv p/(a_0H)$ and $n\equiv N-N_0$, the quanta have the energies $\omega=H(y^2e^{-2n}+\Omega^2n^2)^{1/2}$. \emph{Energy-density fraction:} $\alpha=\rho_\psi/(3M_{\mathrm{P}}^2H^2)$. \emph{Anisotropy:} Only the gradients of $\psi$ carry anisotropic stress, $T_{ij}\supset\partial_i\psi\,\partial_j\psi/a^2$, and their mean is the kinetic pressure of the gas, $\langle T_{ij}\rangle=P_\psi\delta_{ij}$. As a naive estimate, we therefore identify the anisotropy parameter with the equation of state of the gas, $\beta=w\equiv P_\psi/\rho_\psi$, so that $\beta=1/3$ for relativistic quanta and $\beta\to0$ as they become nonrelativistic. As a result,
\begin{equation}\label{eq:baBurst}
\beta\alpha=\frac{H^2e^{-5n}}{18\pi^2M_{\mathrm{P}}^2}\int_0^\infty\!\frac{dy\,y^4\,e^{-\pi y^2/\Omega}}{\sqrt{y^2e^{-2n}+\Omega^2n^2}} .
\end{equation}
\emph{Scale:} We identify $k_*$ with the root-mean-square momentum of the quanta, $\langle p^2\rangle=3\Omega a_0^2H^2/(2\pi)$, i.e., $\kappa(N)=\sqrt{3\Omega/(2\pi)}\,e^{-n}$. Since $k_*$ is constant in comoving units, Eq.~\eqref{eq:sum} takes the form
\begin{equation}
    \mathcal{P}_h^\mathrm{ind}(k) = 96\,F^2(k/k_*)\Bigg[\int\limits_0^{+\infty}\!\!\!\mathrm{d}n\,W\Big(\frac{k}{a_0 H}e^{-n}\Big)\,\beta\alpha\Bigg]^2 .
\end{equation}

Figure~\ref{fig:spectra}(d) shows the cases $\Omega=10^2$ and $10^4$. The rule reproduces the $k^3$ rise, the position of the maximum, and the subsequent oscillations, and it follows the full result around the maximum for both values of $\Omega$. The CS estimate has the same shape, $\propto k^3W^2(k/a_0H)$, but with its coefficient set to unity, it lies above the full result, the more so the smaller $\Omega$ is.


\emph{Conclusions.}---We derived a rule of thumb for the tensor power spectrum induced by a generic source during inflation. Our central result, Eq.~\eqref{eq:sum}, expresses this spectrum through a single time integral that involves three characteristics of the source: its energy fraction, the anisotropy of its stress, and its characteristic momentum. In the four models considered, we used neither the mode functions nor the stress correlator of the source to apply the rule: $\beta$ and $\kappa$ were estimated from elementary considerations, namely the maximal anisotropy and the energy-weighted momentum for gauge fields, a null fluid and the bubble size for colliding walls, and the equation of state and the root-mean-square momentum for a gas of particles. Despite these simple estimates, the rule reproduces spectra of very different origin and shape, spanning many orders of magnitude, and agrees well with the full computations around their maxima, i.e., in the part relevant for observations. This includes the regime of strong backreaction, in which existing fitting formulas fail.

The limitations of the rule follow from its assumptions. First, the ansatz for $F(y)$ fixes the amplitude of the white-noise tail of the stress spectrum relative to its peak, whereas for realistic sources the two are independent characteristics; the rule is therefore less accurate for modes that are sourced only by this tail. Second, being based on full coherence, it overestimates the signal from sources that decohere quickly. These issues, the helicity-resolved spectra, and the determination of the parameters from the stress correlator are addressed in the companion paper~\cite{companion}.

Since the rule requires only background quantities, it can be applied at negligible cost to any background solution, whether analytic, obtained with the GEF, or from a lattice simulation. Its prediction is then only as reliable as this input. In axion inflation with strong backreaction, for instance, lattice simulations~\cite{Caravano:2022epk,Figueroa:2023oxc,Sharma:2024nfu} show that the dynamics of the source differs substantially from that in the homogeneous picture underlying the GEF, so that the rule evaluated on a homogeneous background cannot reproduce their results. It suffices, however, to know how the inhomogeneous dynamics modifies the source, e.g., that the power of the gauge field is shifted to the ultraviolet while the field amplitudes remain nearly the same. With the parameters of the rule adjusted accordingly, it can be used to predict the tensor spectrum also in this case. Thus, instead of a full-scale lattice simulation that includes tensor perturbations, a basic one for the inflaton and the gauge field is sufficient, as we will illustrate in the companion paper~\cite{companion}. More generally, the rule may be useful for (i) fast parameter scans and forecasts for CMB, pulsar-timing, and interferometer searches, where a full computation at every point is too expensive; (ii) sources for which an exact computation is not yet available, e.g., several coupled sectors or strongly backreacting and inhomogeneous regimes; (iii) phase transitions and defect networks beyond the envelope approximation; and (iv) independent checks of numerical codes and of the range of validity of fitting formulas.

Finally, in times where machines can easily produce numerical results, our rule allows one to open the black box behind the code: thanks to the clear physical definition of its input parameters, our rule of thumb supplements the output of complicated, more exact calculations by a simple estimate that nourishes human understanding. 

\emph{Acknowledgments.}---K.\,S. is a member of the NANOGrav Collaboration. NANOGrav is supported by NSF Physics Frontier Center award no.~2020265. K.\,S. is an affiliate member of the Kavli Institute for the Physics and Mathematics of the Universe at the University of Tokyo and supported by the World Premier International Research Center Initiative (WPI), MEXT, Japan (Kavli IPMU). The work of O.\,S. is funded by the Deutsche Forschungsgemeinschaft (DFG, German Research Foundation) --- project number 565969529. 

\emph{AI disclosure.}---We used Claude Opus 5.5 and Fable 5.2 via a Claude Team Plan for Scientists for assistance with code generation and language editing. We cross-checked and validated all contributions by Claude and take full responsibility for the entire content of the paper.


\end{document}